\documentclass[11pt]{article}

\usepackage[T1]{fontenc}
\usepackage[margin=1in]{geometry}
\usepackage{mathtools,amssymb,amsthm}
\usepackage{microtype}
\usepackage{graphicx,booktabs,enumitem}
\usepackage{xcolor}
\usepackage{tikz}
\usetikzlibrary{arrows.meta,decorations.pathreplacing}
\usepackage[hidelinks]{hyperref}
\usepackage[capitalize,nameinlink,noabbrev]{cleveref}

\usepackage{amsmath,amssymb,array,booktabs,longtable}

\usepackage[title]{appendix}

\theoremstyle{plain}
\newtheorem{theorem}{Theorem}[section]
\newtheorem{lemma}[theorem]{Lemma}
\newtheorem{corollary}[theorem]{Corollary}

\crefname{claim}{Claim}{Claims}
\newtheorem{fact}[theorem]{Fact}

\theoremstyle{definition}
\newtheorem{definition}[theorem]{Definition}

\theoremstyle{remark}

\crefname{fact}{Fact}{Facts}
\Crefname{fact}{Fact}{Facts}  % For uppercase \Cref

\renewcommand{\epsilon}{\varepsilon}

\numberwithin{equation}{section}

\newcommand{\Z}{\mathbb{Z}}

\newcommand{\F}{\mathbb{F}}

\newcommand{\bits}{\{0,1\}}
\newcommand{\ind}{\mathbf{1}}

\newcommand{\smallcode}{\mathcal{V}}
\newcommand{\bigcode}{\mathcal{W}}
\newcommand{\cgip}{\mathsf{CodedGIP}}
\newcommand{\calA}{\mathcal{A} }
\newcommand{\calX}{\mathcal{X} }
\newcommand{\gip}{\mathsf{GIP} }

\DeclareMathOperator{\poly}{poly}

\providecommand{\RNOF}{\mathsf{R}_k}
\providecommand{\NNOF}{\mathsf{N}_k}
\providecommand{\DNOF}{\mathsf{D}_k}
\providecommand{\coRPNOF}{\mathsf{coRP}_k^{cc}}
\providecommand{\NPNOF}{\mathsf{NP}_k^{cc}}
\providecommand{\BPPNOF}{\mathsf{BPP}_k^{cc}}

\newcommand{\ba}{\mathbf{a}}
\newcommand{\bb}{\mathbf{b}}
\newcommand{\bc}{\mathbf{c}}

\newcommand{\bu}{\mathbf{u}}
\newcommand{\bv}{\mathbf{v}}

\newcommand{\bx}{\mathbf{x}}
\newcommand{\by}{\mathbf{y}}

\newcommand{\ignore}[1]{{}}

\definecolor{HaoyuBlue}{RGB}{25,90,175}

\title{An Explicit and Optimal Separation of BPP from NP in Number-on-Forehead Communication Complexity}
\author{%
  Haoyu Wang\thanks{Penn State University.
    Email: \href{mailto:hjw5492@psu.edu}{\texttt{hjw5492@psu.edu}}.}
  \and
  Yimeng Wang\thanks{University of California, Los Angeles.
    Email: \texttt{kobewang1359@ucla.edu}.}
  \and
  Pei Wu\thanks{Penn State University.
    Email: \href{mailto:pei.wu@psu.edu}{\texttt{pei.wu@psu.edu}}.}%
}
\date{}

\begin{document}
\maketitle

\begin{abstract}
\normalsize
For every fixed $k\ge3$, we construct an explicit total Boolean function in the $k$-player number-on-forehead model with public-coin randomized communication complexity $O_k(1)$ and nondeterministic communication complexity $\Omega_k(n)$, where $n$ is the number of bits on each forehead. For three players, our construction improves the strongest previously known explicit separation, due to Kelley and Lyu (FOCS 2025) building on Kelley, Lovett, and Meka (STOC 2024), from constant randomized versus $\Omega(n^{1/2})$ nondeterministic communication to the optimal constant versus linear separation. Our construction uses algebraic geometry codes to preserve the nondeterministic hardness of generalized inner product while enabling a randomized protocol with constant communication.
\end{abstract}

\clearpage

% \noindent\textbf{Note on this version.}
% We had intended to polish this paper further before releasing it.
% In light of recent rumors, we are making the current version available
% now and will update it with a more polished presentation :)

% Uncomment for a longer manuscript.
% \tableofcontents

%%% >>> begin intro.tex
\section{Introduction}
\label{sec:intro}

The number-on-forehead (NOF) model, introduced by Chandra, Furst,
and Lipton~\cite{CFL83}, is a central model of multiparty
communication complexity. An input consists of $k$ strings of $n$
bits, and player $i$ sees every string except the one on forehead
$i$. The players communicate on a public blackboard to compute a
Boolean function of the input, with the goal of minimizing the number
of bits communicated. The model has many applications, for example
to circuit lower bounds~\cite{HG91,BH12}, pseudorandomness~\cite{BNS92,Vio07},
proof complexity~\cite{BPS07}, data structures~\cite{Pat10}, and
additive combinatorics~\cite{AS20,LS21,KLM24}. The extensive overlap among the
players' views makes proving lower bounds for explicit functions
challenging, even for three players.

A basic question in this model is how randomness and nondeterminism
affect the amount of communication required. Randomized protocols
use shared random bits and may err with small probability, while
nondeterministic protocols verify certificates of acceptance without
error. The intersection problem shows that nondeterminism can be
exponentially more powerful than randomness. It asks whether $k$
subsets of an $n$-element universe have a common element, and is the
complement of set disjointness. For fixed $k$, a common element can
be certified using $O(\log n)$ bits, whereas deciding whether one
exists requires $\Omega_k(\sqrt n)$ randomized
communication~\cite{Sher14}.

We study the reverse direction: how much more efficient can
randomized protocols be than nondeterministic protocols? For two
players, an elementary example gives the optimal separation:
equality has a constant-cost public-coin randomized protocol but
requires $\Omega(n)$ nondeterministic communication. For three
players, however, equality of all three strings can be decided
deterministically with two bits: two players each report whether the
two strings they see are equal.

Whether a comparable separation holds for three or more players
remained open until Beame, David, Pitassi, and
Woelfel~\cite{BDPW10} proved its existence nonconstructively. For
every fixed number of players, they obtained total NOF functions
with constant public-coin randomized
communication, one-sided error, and linear nondeterministic
communication. They also gave explicit functions with constant randomized
cost and an $\Omega(\log n)$ nondeterministic lower bound for every fixed
$k\ge3$.
% BDPW10: Corollary 4.14 gives the deterministic lower bound, and
% Theorem 3.4 gives D_k(f) <= N_k(f)+k-1 for graph functions.

Making the optimal separation explicit proved much harder. For three
players, Kelley, Lovett, and Meka~\cite{KLM24} constructed a function
with constant randomized complexity and nondeterministic complexity
$\Omega(n^{1/3})$. Their proof builds on techniques from Kelley and
Meka's breakthrough on three-term arithmetic progressions~\cite{KM23},
extending them to a non-arithmetic setting. Kelley and Lyu~\cite{KL25}
subsequently improved the lower bound for the same function to
$\Omega(n^{1/2})$. Thus, even for three players, strong explicit
separations required substantial advances, while an explicit
construction achieving the optimal separation for every fixed number
of players remained open.\footnote{Related progress concerns
Exactly-$N$~\cite{CFL83}, which asks whether $k$ input integers in $[N]$
sum to $N$. With $n=\Theta(\log N)$ bits per forehead, this problem has
constant randomized complexity. Jaber, Liu, Lovett, Ostuni, and
Sawhney~\cite{JLL25} proved nondeterministic lower bounds of
$n^{\Omega(1)}$ for three players and $\Omega(\log\log\log n)$ for four
players. Their three-player bound inherits exponent $1/600$ from their
corners theorem; the authors do not attempt to optimize it.}

We resolve this problem. For every fixed $k\ge3$, we construct an
explicit total function with constant randomized complexity and linear
nondeterministic complexity, matching the nonconstructive separation
of Beame, David, Pitassi, and Woelfel~\cite{BDPW10}. For three players,
this strengthens the previous $\Omega(n^{1/2})$ lower bound to the
optimal $\Omega(n)$. Our function is different from the function studied
in~\cite{KLM24,KL25}, and our proof is algebraic rather than combinatorial.

\subsection{Main results}\label{sec:prelim-model}

Write $\RNOF(\mathsf F)$, $\NNOF(\mathsf F)$, and $\DNOF(\mathsf F)$
for the public-coin randomized, nondeterministic, and deterministic
NOF communication complexity of $\mathsf F$, respectively. Randomized
protocols must err with probability at most $1/3$ on every input. See \cref{sec:prelim} for the formal definitions. The number of players $k$ is fixed, and
implicit constants may depend on $k$.

\begin{theorem}[Explicit constant-cost separation]\label{thm:main}
For every fixed integer $k\ge3$, there is an explicit family of total
functions $\mathsf F_n:(\bits^n)^k\to\bits$ such that, for all sufficiently
large $n$,
\[
  \RNOF(\mathsf F_n)=O_k(1),
  \qquad
  \NNOF(\mathsf F_n)=\Omega_k(n).
\]
The randomized protocol is one-sided: it accepts every $1$-input with probability one
and accepts every $0$-input with probability at most $1/3$.
\end{theorem}

The linear lower bound is optimal up to a constant factor. For any
total function, one player can send the $n$-bit input hidden from
another player, who can then compute and announce the answer.
The functions $\mathsf F_n$ are highly explicit, computable in polynomial time.

Following~\cite{BDPW10}, let $\BPPNOF$, $\NPNOF$, and $\mathsf{P}_k^{cc}$
be the classes of function families with public-coin randomized,
nondeterministic, and deterministic NOF protocols of cost
$(\log n)^{O(1)}$, respectively. Let $\coRPNOF\subseteq\BPPNOF$ be the
subclass whose protocols accept
every $1$-input with probability one. \cref{thm:main} gives the following separation.

\begin{corollary}\label{cor:class-separation}
For every fixed $k\ge3$,
\[
  \coRPNOF\not\subseteq\NPNOF,
  \qquad\text{and hence}\qquad
  \BPPNOF\not\subseteq\NPNOF.
\]
\end{corollary}

Since deterministic communication is at least nondeterministic
communication,
\cref{thm:main,cor:class-separation} also give the following optimal separations, which were unknown previously for general NOF protocols.\footnote{For one-way protocols, an optimal explicit separation was obtained in \cite{YZ25}.}

\begin{corollary}[Randomized versus deterministic communication]\label{cor:deterministic-separation}
For every fixed $k\ge3$, the explicit family $(\mathsf F_n)$ from
\cref{thm:main} satisfies, for all sufficiently large $n$,
\[
  \RNOF(\mathsf F_n)=O_k(1),
  \qquad
  \DNOF(\mathsf F_n)=\Omega_k(n).
\]
Furthermore,
\[
  \coRPNOF\not\subseteq\mathsf{P}_k^{cc},
  \qquad\text{and hence}\qquad
  \BPPNOF\not\subseteq\mathsf{P}_k^{cc}.
\]
\end{corollary}

\medskip
The main difficulty in establishing \cref{thm:main} is that proving explicit
nondeterministic lower bounds in the NOF model is highly nontrivial for many candidate functions one can come up with. We take advantage of the generalized
inner product (GIP) function, for which a strong lower bound is
known~\cite{BNS92}. Our construction embeds GIP inside an identity
between codewords. Code distance makes the identity cheap to test at
random coordinates. On a suitable set of coordinates, the codewords
are unrestricted, allowing us to use the GIP bound to show that every
accepting cylinder intersection is small.

\subsection{Construction and proof outline}
\begin{figure}[t]
\centering
\begin{tikzpicture}[x=0.38cm,y=0.48cm,font=\footnotesize]
  \def\ncol{18}\def\nS{7}\def\tcol{14}\def\gap{0.6}
  \colorlet{Wcol}{blue!8}\colorlet{Scol}{blue!28}\colorlet{Wtcol}{gray!22}
  \colorlet{tcol}{red!70!black}
  \foreach \i in {1,2,3}{
    \foreach \j in {0,1,2}{
      \pgfmathsetmacro{\y}{-((\i-1)*(3+\gap)+\j)}
      \foreach \x in {0,...,17}{
        \ifnum\j=2 \fill[Wtcol] (\x,\y) rectangle ++(1,-0.85);
        \else \ifnum\x<\nS \fill[Scol] (\x,\y) rectangle ++(1,-0.85);
              \else \fill[Wcol] (\x,\y) rectangle ++(1,-0.85); \fi
        \fi
        \ifnum\i=1 \ifnum\x=\tcol \fill[red!25] (\x,\y) rectangle ++(1,-0.85); \fi\fi
        \draw[gray!55] (\x,\y) rectangle ++(1,-0.85);
      }
    }
    \pgfmathsetmacro{\ya}{-((\i-1)*(3+\gap))-0.42}
    \pgfmathsetmacro{\yb}{\ya-1}\pgfmathsetmacro{\yc}{\ya-2}
    \node[anchor=east] at (-0.2,\ya) {$\ba_1^{(\i)}$};
    \node[anchor=east] at (-0.2,\yb) {$\ba_2^{(\i)}$};
    \node[anchor=east] at (-0.2,\yc) {$\bc^{(\i)}$};
    \pgfmathsetmacro{\ytop}{-((\i-1)*(3+\gap))}\pgfmathsetmacro{\ybot}{\ytop-2.85}
    \draw[decorate,decoration={brace,amplitude=4pt}]
      (\ncol+0.3,\ytop) -- (\ncol+0.3,\ybot) node[midway,right=5pt] {forehead \i};
  }
  \pgfmathsetmacro{\ybottom}{-(2*(3+\gap)+2)-0.85}
  \draw[tcol,very thick] (\tcol-0.08,0.12) rectangle (\tcol+1.08,\ybottom-0.12);
  \draw[decorate,decoration={brace,amplitude=5pt}]
    (0,0.35) -- (\nS,0.35) node[midway,above=6pt] {information set $S$};
  \node[above=1pt,tcol] at (\tcol+0.5,0.25) {random coordinate $t$};
  \node[align=center,anchor=north,blue!55!black] at (\nS/2,\ybottom-0.45)
    {sum of \eqref{eq:intro-identity} over $S$:\\ a GIP of length $\ell\cdot\dim\smallcode$};
  \node[align=center,anchor=north,tcol] at (\tcol+0.5,\ybottom-0.45)
    {$\sum_h\prod_i\ba_h^{(i)}(t)=\sum_i\bc^{(i)}(t)$\\[1pt] checked by player $1$};
  \node[anchor=north] at (\ncol/2,\ybottom-2.5) {%
    \tikz\fill[Wcol,draw=gray!55] (0,0) rectangle (0.35,0.3); codewords of $\smallcode$\quad
    \tikz\fill[Scol,draw=gray!55] (0,0) rectangle (0.35,0.3); their free entries on $S$\quad
    \tikz\fill[Wtcol,draw=gray!55] (0,0) rectangle (0.35,0.3); codewords of $\bigcode$\quad
    \tikz\fill[red!25,draw=gray!55] (0,0) rectangle (0.35,0.3); sent by player $2$};
\end{tikzpicture}
\caption{The construction for $k=3$ players and $\ell=2$. Each row is a vector in $\F_q^r$, and $\ba(t)$ denotes the entry of row $\ba$ in column $t$. Forehead $i$ carries the rows $\ba_1^{(i)},\ba_2^{(i)},\bc^{(i)}$. The randomized protocol checks~\eqref{eq:intro-identity} at a single random column $t$, where player~$2$ sends player~$1$ the three entries of forehead~$1$. The lower bound uses the columns of an information set $S$, where the factor entries are free and the sum of~\eqref{eq:intro-identity} over them is a GIP.}
\label{fig:construction}
\end{figure}
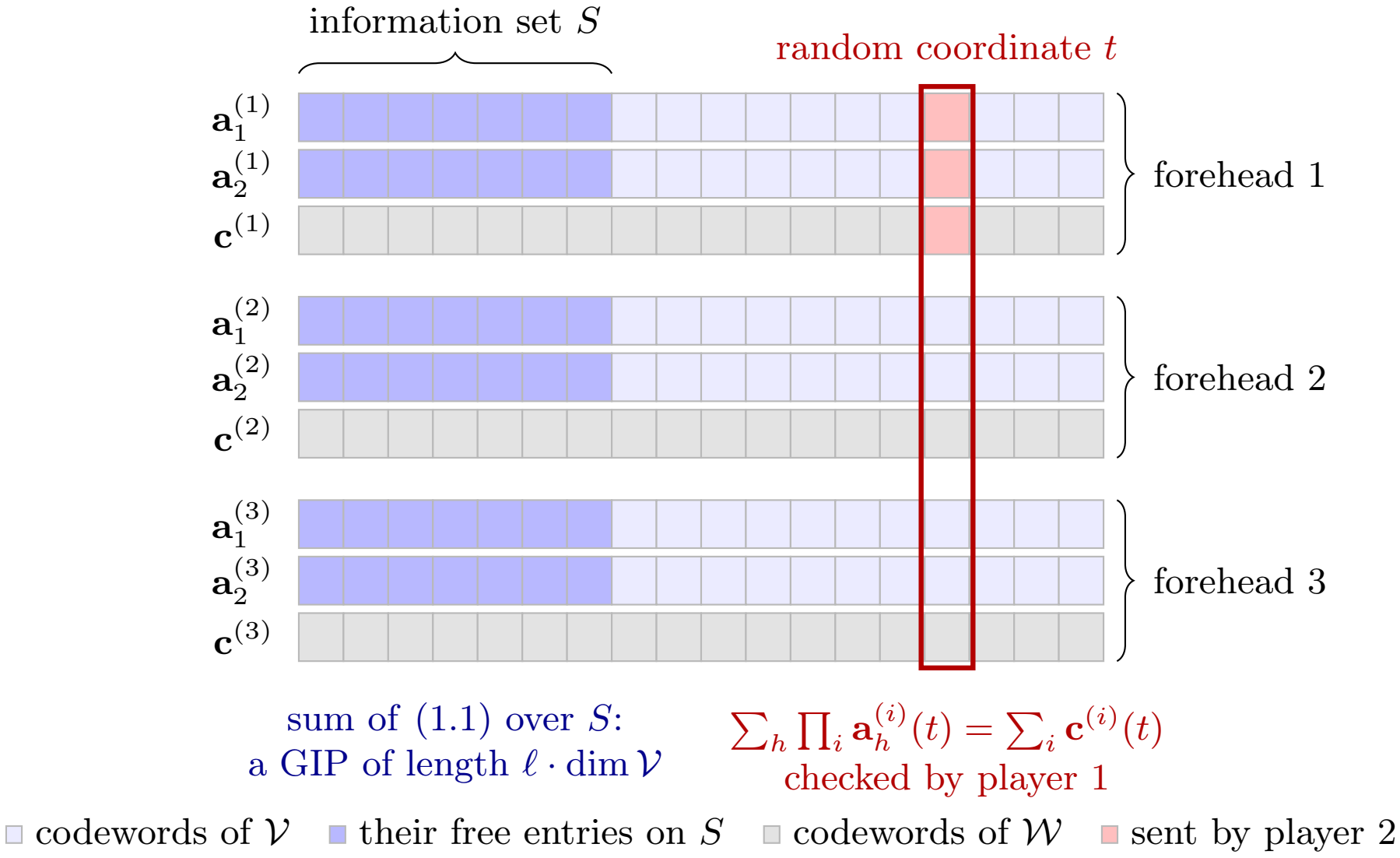

In our NOF function construction, forehead $i$ carries $\ell$ factor vectors
$\ba_1^{(i)},\ldots,\ba_\ell^{(i)}$ and one vector $\bc^{(i)}$, all in
$\F_q^r$. The function accepts exactly when
\begin{equation}\label{eq:intro-identity}
  \sum_{h=1}^{\ell}
    \ba_h^{(1)}\odot\cdots\odot\ba_h^{(k)}
  =\sum_{i=1}^{k}\bc^{(i)}.
\end{equation}
Here $\odot$ denotes coordinatewise multiplication of vectors in
$\F_q^r$, and $\ell$ is a constant depending only on $k$;
see \cref{fig:construction}.
Our starting point is to test~\eqref{eq:intro-identity} by checking a
randomly sampled coordinate. For this to work, every false identity
should fail at a constant fraction of coordinates. We would therefore
like to take the factors from a linear code $\smallcode\subseteq\F_q^r$ whose coordinatewise products
remain in another linear code $\bigcode\subseteq\F_q^r$ of large
relative distance:
\[
  \ba_1\odot\cdots\odot\ba_k\in\bigcode
  \qquad\text{for all }\ba_1,\ldots,\ba_k\in\smallcode.
\]
If each $\ba_h^{(i)}$ belongs to $\smallcode$ and each $\bc^{(i)}$
belongs to $\bigcode$, then both sides of~\eqref{eq:intro-identity} lie in $\bigcode$. Their difference is
therefore either zero or nonzero on a constant fraction of coordinates.

Reed--Solomon codes already have this property~\cite{Couvreur22}:
multiplying $k$ polynomials of degree below $r/(2k)$ gives a polynomial
of degree below $r/2$. So we can take $\smallcode$ and $\bigcode$ to be
the evaluations of such polynomials on $r$ points of $\F_q$, with
$q\ge r$. Then $\bigcode$ has relative distance at least $1/2$ and
$\dim\bigcode\le k\cdot\dim\smallcode$. With these codes, the
construction above already gives an explicit function with
$\RNOF=O_k(\log n)$ and $\NNOF=\Omega_k(n)$, which suffices for
\cref{cor:class-separation}. The only cost is that the field must grow
with the block length, so each field symbol takes $O(\log n)$ bits.

To establish the optimal separation, we use algebraic geometry codes. Algebraic geometry codes have the same property over a fixed
field~\cite{Couvreur22,Rand15}, which brings the randomized cost down
to $O_k(1)$. We can take $q$ to be a power of two
depending only on $k$, which we treat as a constant from now on, with $\dim\smallcode=\Theta_k(r)$,
$\dim\bigcode=O_k(\dim\smallcode)$, and constant relative distance for
$\bigcode$.

We take every $\ba_h^{(i)}\in\smallcode$ and every $\bc^{(i)}\in\bigcode$.
At each public random coordinate $t$, player $2$ sends the $\ell+1$
field symbols $\ba_1^{(1)}(t),\ldots,\ba_\ell^{(1)}(t),\bc^{(1)}(t)$
hidden from player $1$, who checks the identity at $t$ and announces
the result. This costs $O_k(1)$ bits, and a constant number of
repetitions rejects every $0$-input with probability at least $2/3$.
The function remains total if each forehead holds the messages of its codewords as a bit string, so
every bit string is a valid input.

% Forehead $i$ encodes $b$ codewords
% $\ba_{i,1},\ldots,\ba_{i,b}\in\calC$ and an additive share
% $\bc_i\in\calW$. The function accepts exactly when
% \eqref{eq:intro-identity} holds at all $N$ positions. At each coordinate, the
% left-hand side is a generalized inner product (GIP), and the shares on the
% right-hand side specify its claimed value.

% Encoding codewords by their coefficients in fixed bases gives a
% total Boolean function with $n=\Theta_k(N)$ bits per forehead;
% padding extends the construction to every sufficiently large input
% length.

% \paragraph{Random-coordinate verification.}
% The difference between the two sides of~\eqref{eq:intro-identity}
% belongs to $\calW$ by the product containment above. Thus a false
% identity fails at a constant fraction of coordinates. At a public
% random coordinate, player $2$ sends the field symbols hidden from
% player $1$, who checks the identity using $O_k(1)$ communication
% bits. Every true identity passes; a false one is rejected with
% constant probability. A constant number of repetitions reduces the
% error below $1/3$.

\paragraph{Nondeterministic lower bound.}
The hardness is inherited from GIP. Choose an \emph{information set} $S$
for $\smallcode$: a set of $\dim\smallcode$ coordinates on which every
assignment of field symbols extends uniquely to a codeword. The $\ell$
factors on each forehead are then determined by an unrestricted vector
in $\F_q^{\ell\cdot\dim\smallcode}$, namely their values on $S$.
Fix $\bc^{(1)},\ldots,\bc^{(k)}$ and sum~\eqref{eq:intro-identity} over $S$:
\[
  \underbrace{\sum_{t\in S}\sum_{h=1}^{\ell}
       \prod_{i=1}^{k}\ba_h^{(i)}(t)}_{\text{generalized inner product}}
  =\sum_{t\in S}\sum_{i=1}^{k}\bc^{(i)}(t).
\]
Thus on all $1$-inputs with these $\bc^{(i)}$, the $k$-player GIP of
length $\ell\cdot\dim\smallcode$ over $\F_q$ takes one fixed value.

A cost-$d$ nondeterministic protocol covers the $1$-inputs by at most
$2^d$ accepting cylinder intersections. To lower bound $d$, we compare
the measure of one such intersection with the total measure of the
$1$-inputs under the uniform distribution on inputs.
After fixing the $\bc^{(i)}$, passing from each factor codeword to its
coordinates on $S$ is a bijection on each forehead, preserving cylinder
intersections and the conditional uniform distribution. By the GIP
bound~\cite{BNS92,BHK01,BDPW10}, a cylinder intersection on which GIP
is constant has measure at most $2^{-\gamma\ell\cdot\dim\smallcode}$ for some
constant $\gamma>0$. So every accepting cylinder intersection of $\mathsf F_n$
has measure at most $2^{-\gamma\ell\cdot\dim\smallcode}$, conditioned on any fixing of the
$\bc^{(i)}$ and therefore also unconditionally. The $1$-inputs have
measure $q^{-\dim\bigcode}=2^{-O_k(\dim\smallcode)}$, since the factors
and $\bc^{(1)},\ldots,\bc^{(k-1)}$ determine $\bc^{(k)}$. Comparing these
measures gives
\[
  2^d \ge 2^{\,\gamma\ell\cdot\dim\smallcode-O_k(\dim\smallcode)}.
\]
The density of the $1$-inputs does not depend on $\ell$, whereas the GIP
bound strengthens as $\ell$ increases. Taking $\ell$ to be a sufficiently
large constant therefore gives $d=\Omega_k(\dim\smallcode)$, which is
$\Omega_k(n)$ because each
forehead holds $n=(\ell\cdot\dim\smallcode+\dim\bigcode)\log
q=\Theta_k(\dim\smallcode)$ bits.
% The explicit construction of~\cite{BDPW10} also uses finite-field GIP,
% with its value placed on a separate forehead, and obtains a logarithmic
% lower bound through a mixing argument. Our encoding exposes a $k$-player
% GIP within each accepting cylinder intersection after the $\bc^{(i)}$ are
% fixed, yielding the direct measure comparison above.

% \yimeng{We should probably add a paragraph discussing previous literature in TCS using AG-code and this coordinate-wise multiplication. }
% \pnote{my suggestions is actually don't survey AG code applications here. it's a distraction. the advantage of this paper is exactly once the pieces (as black boxes) are ready, the high level idea is simple and elegant. Here we have a very beautiful and short story to tell, so we should just go straight and tell the story. The discussion on AG codes should go to appendix.}

% \paragraph{AG codes in TCS.}

\paragraph{Organization.}
\cref{sec:prelim} gives the preliminaries. \cref{sec:coded-gip}
defines the coded GIP function and the codes we use.
\cref{sec:protocol} gives the randomized protocol, and
\cref{sec:lower_bound} proves the nondeterministic lower bound. The
appendix contains the construction of the Garcia--Stichtenoth codes.
%%% <<< end intro.tex
%%% >>> begin preliminary.tex
\section{Preliminaries}\label{sec:prelim}
All logarithms are to base $2$. Let $[r]=\{1,\ldots,r\}$. For a prime power $q$ and integer $r\ge1$, write $\F_q^r$ for the vector space of length-$r$ vectors over $\F_q$.
For $\ba\in\F_q^r$, write $\ba(t)$ for its $t$-th coordinate and $\ba|_S$ for its
restriction to  a subset $S\subseteq[r]$.
The notation $O_k(\cdot)$, $\Omega_k(\cdot)$, and $\Theta_k(\cdot)$
allows implicit constants to depend on the number of players $k$.

\paragraph{Linear codes.}
We call $\smallcode\subseteq\F_q^r$ a \textit{linear code} if it is a linear subspace of $\F_q^r$.
For $\bu\in\F_q^r$, let $\|\bu\|_0$ be the number of its nonzero entries.
The \textit{minimum distance} of a nonzero linear code $\smallcode$ is
\[
\mathsf{dist} (\smallcode):=\min_{\bu\in\smallcode\setminus\{\mathbf0\}}\|\bu\|_0.
\]
Given a linear code $\smallcode$, define its $k$-product by
\[
\smallcode^{\odot k}:=\operatorname{span}_{\F_q}
\{\bu_1\odot\cdots\odot\bu_k:\bu_i\in\smallcode,\ i\in[k]\},
\]
where $\odot$ denotes coordinatewise multiplication in $\F_q^r$.

\paragraph{Information sets.}
Let $\smallcode\subseteq\F_q^r$ have dimension $m$.
A set $S\subseteq[r]$ is an \textit{information set} if $|S|=m$ and
the map sending each codeword $\ba\in\smallcode$ to $\ba|_S\in\F_q^m$
is a bijection.
A \textit{generator matrix} of $\smallcode$ is a matrix whose rows form
a basis of $\smallcode$.
It has rank $m$, so choosing $m$ linearly independent columns gives
an information set.
Let $\rho_S:\F_q^m\to\smallcode$ be the inverse of the restriction
map $\ba\mapsto\ba|_S$.
For $\ba\in\smallcode$ and $\by\in\F_q^m$,
$\rho_S(\by)|_S=\by$ and $\rho_S(\ba|_S)=\ba$.
If $\ba$ is uniform in $\smallcode$, the bijection gives
$\Pr[\ba|_S=\by]=q^{-m}$ for every $\by\in\F_q^m$.

\paragraph{NOF communication.}
For a Boolean function $\mathsf F:\calX_1\times\cdots\times\calX_k\to\bits$,
player $i$ sees every input block except the $i$th. The players
communicate on a public blackboard, and local computation is free.
In a deterministic protocol, each message is determined by the
blackboard so far and the inputs visible to the speaker.
A public-coin randomized protocol also
has access to shared random bits, which are free. Its cost is the
maximum communication over inputs and random choices, and
$\RNOF(\mathsf  F)$ is the minimum cost with error at most $1/3$ on every
input. A protocol has one-sided error if it accepts every $1$-input with
probability one.

A nondeterministic protocol provides the players with a common certificate of a fixed length, which they verify by a
deterministic NOF protocol. A $1$-input has some certificate causing the protocol to
accept, whereas no certificate is accepted on a $0$-input.
The cost of a nondeterministic protocol is the certificate length plus the worst-case communication cost of the verification protocol.
We write $\NNOF(\mathsf F)$ for the minimum such cost. We write $\DNOF(\mathsf F)$ for the minimum worst-case communication cost of a deterministic protocol for $\mathsf{F}$.

\paragraph{Cylinder intersections.}
Given a product space $\calX_1\times\cdots\times\calX_k$, a set $\calA_i$ is an \textit{$i$-cylinder} if membership in $\calA_i$ does not depend on the $i$th input: whenever $(\bx^{(1)},\ldots,\bx^{(k)})\in\calA_i$, changing $\bx^{(i)}$ to any other element of $\calX_i$ keeps the input in $\calA_i$.
A set $\calA$ is a \textit{cylinder intersection} if $\calA=\bigcap_{i=1}^k\calA_i$ for cylinders $\calA_1,\ldots,\calA_k$. It is \textit{accepting} for a Boolean function  $\mathsf  F$ if
$\calA\subseteq \mathsf  F^{-1}(1)$.

\paragraph{Generalized inner product.}
The generalized inner product (GIP) is
\[
\gip_{q,w}^k(\by^{(1)},\ldots,\by^{(k)})
=\sum_{t=1}^w\prod_{i=1}^k\by^{(i)}(t),
\qquad \by^{(1)},\ldots,\by^{(k)}\in\F_q^w.
\]
%%% <<< end preliminary.tex
%%% >>> begin code_and_function.tex
\newpage

\section{The coded GIP problem}
\label{sec:coded-gip}

\begin{definition}[Compatible codes]
\label{def:multiplicative-code-pair}
Fix an integer $k\ge1$ and $\epsilon,\delta\in(0,1]$.
Two linear codes $\smallcode,\bigcode\subseteq\F_q^r$ are
\textit{$(\epsilon,\delta)$-compatible} for $k$-products if the following hold:
% \begin{align*}
%   &\smallcode^{\odot k} \subseteq \bigcode, && \text{(product containment)}\\
%   &\mathsf{dist}(\bigcode) \ge \delta r,   && \text{(distance of large code)}\\
%   &\dim(\smallcode) \ge \epsilon r.        && \text{(dimension of small code)}
% \end{align*}
\begin{enumerate}[itemsep=\lineskip,parsep=0pt]
    \item \textit{Product containment:} $\smallcode^{\odot k}\subseteq\bigcode$.
    \item \textit{Dimension of the small code:} $\dim(\smallcode)\ge\epsilon r$.
    \item \textit{Distance of the large code:} $\mathsf{dist}(\bigcode)\ge\delta r$.
\end{enumerate}
\end{definition}

Our function tests whether a sum of products of $\smallcode$-codewords
is equal to a sum of $\bigcode$-codewords. Product containment puts
both sides in $\bigcode$, and distance ensures that a uniformly random
coordinate detects a false identity with probability at least $\delta$.
The dimension bound provides a large information set on which we embed
GIP for the nondeterministic lower bound.

Garcia--Stichtenoth codes provide such pairs over a field whose size
is independent of the code length. This allows each sampled coordinate
to be checked with $O_k(1)$ communication.

\begin{theorem}[Garcia--Stichtenoth compatible codes, \cite{GS96,Shum01}]
\label{thm:GScode}
Let $k\ge2$ be a fixed integer, and let $q$ be a power of $4$ satisfying
$
    (32k)^2\le q\le (64k)^2.
$
For every integer $j\ge0$, let $r_j=(q-\sqrt q)q^{j/2}$.
Then there exist linear codes $\smallcode_j,\bigcode_j\subseteq\F_q^{r_j}$
that are $(6/\sqrt q,3/4)$-compatible for $k$-products.

Furthermore, for fixed $q$, generator matrices for both codes can be constructed and
codewords can be encoded deterministically in $\poly(r_j)$ time.
\end{theorem}

Fix $k\ge2$, take $q$ and the code family from \cref{thm:GScode}. For a
fixed level $j\ge0$, write \[\smallcode :=\smallcode_j,\quad
\bigcode :=\bigcode_j,\quad  r:=r_j, \quad m :=m_j:=\dim(\smallcode_j), \quad \widetilde m :=\widetilde m_j:=\dim(\bigcode_j).
\]
By \cref{def:multiplicative-code-pair}, \cref{thm:GScode} and the Singleton bound, the dimensions satisfy
\begin{equation}
       {6r}/{\sqrt q} \le m\le \widetilde m \le r/4 + 1.
    \label{eq:construction-dimension-bounds} 
\end{equation}
Since $q$ depends only on $k$, both code dimensions are $\Theta_k(r)$.

\paragraph{The problem.}
Now we describe our NOF problem: each forehead will encode $\ell$ codewords from $\smallcode$ and one
from $\bigcode$. Set
\[
\ell :=2^{k+2}k,\qquad
    n :=n_j:=(\ell m+\widetilde m)\log q.
\]
Then $n=\Theta_k(r)$ and $m=\Theta_k(n)$. Arbitrary input lengths are
handled by standard padding.
Fix bases of $\smallcode$ and $\bigcode$ and a binary representation of
$\F_q$. Split each $\bx\in\bits^n$ into blocks
\[
    \bx=(\bu_1,\ldots,\bu_\ell,\bv),
    \qquad \forall h\in [\ell],\; \bu_h\in\bits^{m\log q},\quad
    \bv\in\bits^{\widetilde m\log q}.
\]
Interpreting consecutive groups of $\log q$ bits as field elements,
use these blocks as the basis coefficients of codewords
$\ba_1,\ldots,\ba_\ell\in\smallcode$ and $\bc\in\bigcode$.
This gives a bijection between $\bits^n$ and
$\smallcode^{\,\ell}\times\bigcode$. We identify $\bx$ with
$(\ba_1,\ldots,\ba_\ell,\bc)$ under this bijection.

\begin{definition}[$\cgip$ function]\label{def:cgip}
For inputs $\bx^{(1)},\ldots,\bx^{(k)}\in\bits^n$, represented as
$\bx^{(i)}=(\ba_1^{(i)},\ldots,\ba_\ell^{(i)},\bc^{(i)})$,
define the coded generalized inner product function
$\cgip:(\bits^n)^k\to\bits$ by
\[
\cgip(\bx^{(1)},\ldots,\bx^{(k)})=
\ind\left\{\sum_{h=1}^{\ell}\ba_h^{(1)}\odot\cdots\odot\ba_h^{(k)}
=\sum_{i=1}^{k}\bc^{(i)}\right\}.
\]
\end{definition}

In the NOF model, player $i$ sees all input blocks except
$\bx^{(i)}$. We prove the randomized upper bound in \cref{sec:protocol}
and the nondeterministic lower bound in \cref{sec:lower_bound}.

% \paragraph{Padding.}
% For arbitrary sufficiently large $n$, choose the largest $j$ with
% $n_j\le n$ and let $\mathsf F_n$ apply the level-$j$ function $\cgip$ to
% the first $n_j$ bits on each forehead. Since $n_j=\Theta_k(r_j)$ and
% $r_{j+1}/r_j=\sqrt q$, we have $n_j=\Theta_k(n)$. Ignoring the unused
% bits preserves the randomized upper bound, while fixing them to zero
% transfers the nondeterministic lower bound $\Omega_k(n_j)=\Omega_k(n)$.
% This gives the family in \cref{thm:main}.

%%% <<< end code_and_function.tex
%%% >>> begin protocol.tex
\section{Constant-cost randomized communication protocol}
\label{sec:protocol}

In this section, we give a randomized protocol with $O_k(1)$ communication for $\cgip$.
Let
\begin{equation*}
\bb:=
\sum_{h=1}^{\ell}\ba_h^{(1)}\odot\cdots\odot\ba_h^{(k)}-\sum_{i=1}^k\bc^{(i)}.
\end{equation*}
Thus $\cgip=\ind\{\bb=\mathbf0\}$.
By \cref{thm:GScode}, $\bb\in\bigcode$ and
if $\bb\ne\mathbf0$, at least $3r/4$ of its coordinates are nonzero. Therefore checking  one random coordinate suffices.

\begin{theorem}\label{thm:protocol}
There exists a randomized protocol for $\cgip$ in the $k$-player NOF model with cost $O_k(1)$.
When $\cgip=1$, it always outputs $1$; when $\cgip=0$, it outputs $0$ with probability at least $3/4$.
\end{theorem}

\begin{proof}

We first describe the protocol.
The players view their visible input blocks as codewords.
\begin{enumerate}
    \item Choose a uniformly random coordinate $t\in[r]$ by public randomness.
    \item Player~$2$ sends $\ba_1^{(1)}(t),\ldots,\ba_\ell^{(1)}(t),\bc^{(1)}(t)$.
    \item Player~$1$ uses these values and the visible blocks $\bx^{(2)},\ldots,\bx^{(k)}$ to compute
    \[
    \bb(t)=\sum_{h=1}^\ell  \prod_{i=1}^k\ba_h^{(i)}(t)
    -\sum_{i=1}^k\bc^{(i)}(t),
    \]
    and sends the output bit $\ind\{\bb(t)=0\}$.
\end{enumerate}

If $\cgip=1$,  $\bb=\mathbf0$. So the protocol always outputs $1$.
If $\cgip=0$, then $\bb\in\bigcode\setminus\{\mathbf0\}$, and at least $3r/4$ coordinates of $\bb$ are nonzero. Therefore
the protocol  outputs $0$ with probability at least $3/4$. Player~$2$ sees $\bx^{(1)}$ and sends $\ell+1$ field elements, each represented by $\log q$ bits. Since $\ell=2^{k+2}k$ and $q=\Theta(k^2)$, the total cost is
$
(\ell + 1) \log q + 1 = O_k(1).
$
\end{proof}

%%% <<< end protocol.tex
%%% >>> begin lower_bound.tex
\section{Nondeterministic lower bound}
\label{sec:lower_bound}

In this section, we prove the nondeterministic communication lower bound.
A cost-$d$ protocol covers all $1$-inputs by at most $2^d$ accepting cylinder intersections.
Using a known correlation bound for GIP, we show that each accepting cylinder intersection contains only a $2^{-\Omega_k(n)}$ fraction of the $1$-inputs, which  forces $d=\Omega_k(n)$.

\begin{theorem}
\label{thm:lowerbound}
The nondeterministic communication complexity of $\cgip$ satisfies
\[
\NNOF(\cgip)=\Omega_k(n).
\]
\end{theorem}

\subsection{Cylinder intersections and GIP}

We first recall the cylinder-cover bound and a correlation bound for GIP.
%We then show how an information set exposes GIP inside each accepting cylinder intersection of $\cgip$.

\begin{fact}[{\cite[proof of Theorem~3.4]{BDPW10}}]
\label{thm:cylinder-cover}
If $\mathsf F$ has a nondeterministic NOF protocol with cost $d$, then $\mathsf F^{-1}(1)$ can be covered by at most $2^d$ accepting cylinder intersections.
\end{fact}

For any positive integer $w$, let $\nu$ be the uniform distribution on $(\F_q^w)^k$.
The following estimate first appears in~\cite{BHK01}; we use the form stated in~\cite{BDPW10}.

\begin{lemma}[{\cite[Fact~4.11]{BDPW10}}]
\label{thm:gip-bound}
Fix positive integers $k\ge 2$ and $w\ge 1$. Let $q$ be a power of $2$.
For every cylinder intersection $\mathcal B\subseteq(\F_q^{w})^k$ and $\tau\in\F_q$,
\[
\left|\nu\left(\mathcal B\cap(\gip_{q,w}^k)^{-1}(\tau)\right)
      -\frac{\nu(\mathcal B)}q\right|
\le\left(1-\frac1q\right)
\left(1-\left(1-\frac1q\right)^{k-1}\right)^{w/2^{k-1}}.
\]
\end{lemma}

\medskip

After fixing the codewords $\bc^{(1)},\ldots,\bc^{(k)}$, we use an
information set of $\smallcode$ to express each accepting cylinder
intersection in coordinates on which GIP is constant.
Recall that $m=\dim(\smallcode)$, and let $\mu$ and $\nu$ be uniform on $(\bits^n)^k$ and
$(\F_q^{\ell m})^k$, respectively.

\begin{lemma}

\label{clm:information-set-gip}
For every cylinder intersection $\calA\subseteq\cgip^{-1}(1)$ and fixed
$\bc^{(1)},\ldots,\bc^{(k)}\in\bigcode$, there exist a cylinder
intersection $\mathcal B\subseteq(\F_q^{\ell m})^k$ and $\tau\in\F_q$ such that
\[
\nu(\mathcal B)=\mu\bigl(\calA\mid\bc^{(1)},\ldots,\bc^{(k)}\bigr),
\qquad \mathcal B\subseteq(\gip_{q,\ell m}^k)^{-1}(\tau).
\]
\end{lemma}

\begin{proof}
Fix $\calA=\bigcap_{i=1}^k\calA_i\subseteq\cgip^{-1}(1)$ and
$\bc^{(1)},\ldots,\bc^{(k)}\in\bigcode$, where each $\calA_i$ is an
$i$-cylinder.
Choose an information set $S\subseteq[r]$ of $\smallcode$.
The entries on $S$ give unrestricted coordinates for each factor codeword;
summing the acceptance identity over $S$ fixes the GIP of these coordinates.
For $i\in[k]$ and $h\in[\ell]$, write
\[
\by^{(i)}=(\by_1^{(i)},\ldots,\by_\ell^{(i)})\in\F_q^{\ell m},
\qquad \by_h^{(i)}=\ba_h^{(i)}|_S\in\F_q^m.
\]
To write the original cylinder conditions using these entries, recover
each input with the inverse $\rho_S$ defined in~\Cref{sec:prelim}:
\[
\Phi_i:\F_q^{\ell m}\longrightarrow\smallcode^\ell\times\{\bc^{(i)}\},
\qquad
\Phi_i(\by^{(i)})=
\bigl(\rho_S(\by_1^{(i)}),\ldots,\rho_S(\by_\ell^{(i)}),\bc^{(i)}\bigr).
\]
Set $\Phi(\by^{(1)},\ldots,\by^{(k)})
=(\Phi_1(\by^{(1)}),\ldots,\Phi_k(\by^{(k)}))$ and
\[
\mathcal B_i=\Phi^{-1}(\calA_i),\qquad
\mathcal B=\Phi^{-1}(\calA)=\bigcap_{i=1}^k\mathcal B_i.
\]
Changing only $\by^{(i)}$ changes only $\Phi_i(\by^{(i)})$, which does not
affect membership in $\calA_i$.
Hence each $\mathcal B_i$ is an $i$-cylinder, so $\mathcal B$ is a cylinder
intersection.

Next, we verify the conditional measure identity.
The map $\Phi$ is a bijection onto the inputs with the
$\bc^{(i)}$ fixed, which are uniform under $\mu$ conditioned on
$\bc^{(1)},\ldots,\bc^{(k)}$.
Therefore,
\begin{equation*}
\nu(\mathcal B)=\frac{|\mathcal B|}{q^{k\ell m}}
=\mu\bigl(\calA\mid\bc^{(1)},\ldots,\bc^{(k)}\bigr).
\end{equation*}

It remains to show that GIP has a fixed value on $\mathcal B$.
For every $(\by^{(1)},\ldots,\by^{(k)})\in\mathcal B$, summing the acceptance
condition in~\cref{def:cgip} over $t\in S$ gives
\begin{equation*}
\gip_{q,\ell m}^k(\by^{(1)},\ldots,\by^{(k)})
=\sum_{h=1}^{\ell}\sum_{t\in S}\prod_{i=1}^k\ba_h^{(i)}(t)
=\sum_{t\in S}\sum_{i=1}^k\bc^{(i)}(t)=:\tau.
\end{equation*}
Since the $\bc^{(i)}$ are fixed, $\tau\in\F_q$ is independent of
$(\by^{(1)},\ldots,\by^{(k)})$, and
$\mathcal B\subseteq(\gip_{q,\ell m}^k)^{-1}(\tau)$.
\end{proof}

\subsection{The lower bound proof}
We now compare the measure of all $1$-inputs with the measure of a single
accepting cylinder intersection to finish the lower bound proof.

\begin{proof}[Proof of \cref{thm:lowerbound}]
Under the uniform distribution  $\mu$, the codewords $\ba_h^{(i)}$ and $\bc^{(i)}$ are mutually
independent and uniform in $\smallcode$ and $\bigcode$, respectively.

\paragraph{Step 1. Compute the measure of all $1$-inputs.}
Fix all $\ba_h^{(i)}$ and $\bc^{(1)},\ldots,\bc^{(k-1)}$.
The input is a $1$-input exactly when
\[
\bc^{(k)}
=\sum_{h=1}^{\ell}\ba_h^{(1)}\odot\cdots\odot\ba_h^{(k)}
-\sum_{i=1}^{k-1}\bc^{(i)}.
\]
Since $\smallcode^{\odot k}\subseteq\bigcode$ and $\bigcode$ is linear,
the right-hand side lies in $\bigcode$,
so exactly one choice of $\bc^{(k)}$ gives a $1$-input.
Recalling that $\widetilde m=\dim(\bigcode)$, we obtain
\begin{equation}
\label{eq:one-input-mass}
\mu\bigl(\cgip^{-1}(1)\bigr)=q^{-\widetilde m}.
\end{equation}

\paragraph{Step 2. Bound the measure of one accepting cylinder intersection.}
Let $\calA$ be an accepting cylinder intersection and fix
$\bc^{(1)},\ldots,\bc^{(k)}$.
\cref{clm:information-set-gip} gives a cylinder intersection $\mathcal B \subseteq(\F_q^{\ell m})^k$
with $\nu(\mathcal B)=\mu(\calA\mid\bc^{(1)},\ldots,\bc^{(k)})$
and a value $\tau\in\F_q$ such that
$\mathcal B\subseteq(\gip_{q,\ell m}^k)^{-1}(\tau)$.
Since $q$ is a power of $2$, applying  \cref{thm:gip-bound} with $w=\ell m$ we have
\[
\nu(\mathcal B)
=\frac{\left|\nu\bigl(\mathcal B\cap(\gip_{q,\ell m}^k)^{-1}(\tau)\bigr)
-\nu(\mathcal B)/q\right|}{1-1/q}
\le\left(1-\left(1-\frac1q\right)^{k-1}\right)^{\ell m/2^{k-1}}
\le q^{-4km}.
\]
The last inequality uses $\ell=2^{k+2}k$ and $k-1\le\sqrt q$.
By
the measure identity of~\cref{clm:information-set-gip} and  averaging over
$\bc^{(1)},\ldots,\bc^{(k)}$, we have
\begin{equation}
\label{eq:accepting-cylinder-mass}
\mu(\calA)\le q^{-4km}.
\end{equation}

\paragraph{Step 3. Derive the communication lower bound.}
We compare~\eqref{eq:one-input-mass} and~\eqref{eq:accepting-cylinder-mass}
to bound the number of accepting cylinder intersections in any protocol.
Suppose a nondeterministic protocol has cost $d$.
By~\cref{thm:cylinder-cover}, its $1$-inputs are covered by accepting
cylinder intersections $\calA^{(1)},\ldots,\calA^{(s)}$ with $s\le2^d$.
Hence
\[
q^{-\widetilde m}
\le\sum_{a=1}^s\mu(\calA^{(a)})
\le2^d q^{-4km}.
\]
Recall the  parameter choice   $(32k)^2\le q \le (64k)^2$ in \cref{thm:GScode} and the dimensions $ {6r}/{\sqrt q} \le m\le \widetilde m \le r/4 + 1$ in
\eqref{eq:construction-dimension-bounds}. Together with
$n=(\ell m+\widetilde m)\log q$, we obtain
\[
d\ge(4km-\widetilde m)\log q
>\left(\frac r8-1\right)\log q
=\Omega_k(n).\qedhere
\]
\end{proof}
%%% <<< end lower_bound.tex

\clearpage

\begin{appendices}

\appendix
%%% >>> begin appendix.tex
\section{Garcia--Stichtenoth codes}
\label{app:supplementary}

In this appendix, we prove \cref{thm:GScode} using the second Garcia--Stichtenoth tower~\cite{GS96} and the basis algorithm of ~\cite{Shum01}.
Throughout, fix $k$ and $q$ as in \cref{thm:GScode}.

\subsection{Functions, orders, and evaluation}

Let $t$ be a formal variable, and let $\F_q(t)$ consist of the ratios of polynomials over $\F_q$ with nonzero denominators. We work with functions in a field $\mathcal K$ containing $\F_q(t)$ and finite-dimensional over it. A point $P$ is described by an order map $v_P:\mathcal K\to\Z\cup\{\infty\}$ satisfying
\[
 v_P(0)=\infty,\qquad v_P(\mathcal K\setminus\{0\})=\Z,\qquad v_P(c)=0\quad(c\in\F_q\setminus\{0\}),
\]
and, for nonzero $f,g\in\mathcal K$,
\begin{equation}\label{eq:gs-order-rules}
 v_P(fg)=v_P(f)+v_P(g),\qquad v_P(f+g)\ge\min\{v_P(f),v_P(g)\}.
\end{equation}
A positive order means a zero, and a negative order means a pole, whose order is $-v_P(f)$. We call $P$ a \emph{rational point} if every $f$ with $v_P(f)\ge0$ has a unique $c\in\F_q$ such that $v_P(f-c)>0$; we then define $f(P)=c$. The rules in \eqref{eq:gs-order-rules} imply that evaluation preserves addition and multiplication.

For example, in $\F_q(t)$ the point $t=c$ records the exponent of $t-c$ in a rational expression after cancellation. To describe infinity, use $u=1/t$ and examine $u=0$. For nonzero polynomials $A,B\in\F_q[t]$,
\begin{equation*}
 \frac{A(t)}{B(t)}
 =u^{\deg B-\deg A}\frac{u^{\deg A}A(1/u)}{u^{\deg B}B(1/u)},\qquad
 v_\infty(A/B)=\deg B-\deg A.
\end{equation*}
The numerator and denominator of the last fraction have nonzero values at $u=0$, namely the leading coefficients of $A$ and $B$. In particular, $v_\infty(t)=-1$ and $v_\infty(u)=1$.

Fix a rational point $P_\infty$. For an integer $a\ge0$, define the space of functions with no poles except possibly at $P_\infty$, and with pole order at most $a$ there:
\begin{equation*}
 \mathcal L(aP_\infty)
 =\{f\in\mathcal K:v_{P_\infty}(f)\ge-a,\ v_P(f)\ge0\text{ for every }P\ne P_\infty\}.
\end{equation*}
This is a vector space over $\F_q$. The standard Riemann--Roch dimension formula associates to $\mathcal K$ a nonnegative integer $g$, called its \emph{genus}, such that
\begin{equation}\label{eq:gs-dimension-formula}
 a\ge2g-1\quad\Longrightarrow\quad\dim_{\F_q}\mathcal L(aP_\infty)=a+1-g.
\end{equation}
We also use the standard bound that a nonzero function in this space has at most $a$ distinct rational zeros away from $P_\infty$:
\begin{equation}\label{eq:gs-zero-bound}
 0\ne f\in\mathcal L(aP_\infty)\quad\Longrightarrow\quad
 \bigl|\{P\ne P_\infty:P\text{ is rational and }f(P)=0\}\bigr|\le a.
\end{equation}

\subsection{The GS tower and its computation}

The second Garcia--Stichtenoth tower starts with a formal variable $t_0$ and is defined recursively by
\begin{equation}\label{eq:gs-tower}
 \mathcal K_0=\F_q(t_0),\qquad
 \mathcal K_{h+1}=\mathcal K_h(t_{h+1}),\qquad
 t_{h+1}^{\sqrt q}+t_{h+1}=\frac{t_h^{\sqrt q}}{t_h^{\sqrt q-1}+1}\quad(h\ge0).
\end{equation}
At level $j$, let $\mathcal P_j$ consist of the tuples $(a_0,\ldots,a_j)\in\F_q^{j+1}$ satisfying
\begin{equation}\label{eq:gs-point-tuples}
 a_0^{\sqrt q}+a_0\ne0,\qquad
 a_{h+1}^{\sqrt q}+a_{h+1}=\frac{a_h^{\sqrt q}}{a_h^{\sqrt q-1}+1}\quad(0\le h<j).
\end{equation}
Here $\F_{\sqrt q}$ denotes the subfield of $\F_q$ with $\sqrt q$ elements.
All denominators in \eqref{eq:gs-point-tuples} are nonzero. Indeed, if $a^{\sqrt q}+a\ne0$, then
\[
 \frac{a^{\sqrt q}}{a^{\sqrt q-1}+1}
 =\frac{a^{\sqrt q+1}}{a^{\sqrt q}+a}\in\F_{\sqrt q}\setminus\{0\}.
\]
The additive map $y\mapsto y^{\sqrt q}+y$ has exactly $\sqrt q$ roots and takes its values in $\F_{\sqrt q}$, so each element of $\F_{\sqrt q}$ is attained exactly $\sqrt q$ times. Thus there are $q-\sqrt q$ choices for $a_0$ and $\sqrt q$ extensions of every prefix, each still satisfying $a_{h+1}^{\sqrt q}+a_{h+1}\ne0$. Hence
\begin{equation*}
 |\mathcal P_j|=(q-\sqrt q)q^{j/2}=r_j.
\end{equation*}

Garcia and Stichtenoth~\cite{GS96} prove that each tuple $\ba\in\mathcal P_j$ gives a distinct rational point $P_{\ba}$ of $\mathcal K_j$ with $t_h(P_{\ba})=a_h$. They also prove that $t_0$ has a unique pole in $\mathcal K_j$, at a rational point denoted by $P_\infty$, and that
\begin{equation}\label{eq:gs-tower-bounds}
 v_{P_\infty}(t_h)=-q^{(j-h)/2}\quad(0\le h\le j),\qquad
 g\le\frac{r_j}{\sqrt q-1}.
\end{equation}
To compute at $P_\infty$, put $u_h=1/t_h$ in \eqref{eq:gs-tower}, obtaining
\begin{equation*}
 u_h+u_h^{\sqrt q}=\frac{u_{h+1}^{\sqrt q}}{1+u_{h+1}^{\sqrt q-1}},\qquad
 v_{P_\infty}(u_h)=q^{(j-h)/2}.
\end{equation*}
Every $u_h$ has value $0$ at $P_\infty$, the denominator has value $1$, and $v_{P_\infty}(u_j)=1$.

Fix an order of $\mathcal P_j$ and write its points as $P_1,\ldots,P_{r_j}$. For functions with no poles at these points, define
\begin{equation*}\label{eq:gs-evaluation}
 \operatorname{ev}(f)=(f(P_1),\ldots,f(P_{r_j}))\in\F_q^{r_j}.
\end{equation*}
To compute a generator matrix, we need a basis of the chosen function space and its values at these points. For fixed $q$, given $j\ge1$ and an integer $0\le a<r_j$, the algorithm in Section~IV-A and Theorem~7 of ~\cite{Shum01} computes a basis of $\mathcal L(aP_\infty)$ and its evaluations deterministically in $\poly(r_j)$ time. Its even-characteristic assumption holds because $q$ is a power of $4$. For $j=0$, use the basis $1,t_0,\ldots,t_0^a$ and evaluate at the elements $c\in\F_q$ with $c^{\sqrt q}+c\ne0$.

\subsection{The compatible codes}

We choose pole bounds $8r_j/\sqrt q-1$ and $r_j/4-1$ to allow $k$-products while keeping at least $3r_j/4$ nonzero evaluations.

\begin{proof}[Proof of \cref{thm:GScode}]
\textbf{Construction.}
Fix $j\ge0$. In $\mathcal K_j$, set
\begin{equation}\label{eq:gs-code-cutoffs}
 \smallcode_j=\operatorname{ev}\bigl(\mathcal L((8r_j/\sqrt q-1)P_\infty)\bigr),\qquad
 \bigcode_j=\operatorname{ev}\bigl(\mathcal L((r_j/4-1)P_\infty)\bigr).
\end{equation}
These are linear codes. 
Both pole bounds are integers, and \eqref{eq:gs-tower-bounds} together with the choice of $q$ in
\cref{thm:GScode} gives
\begin{equation}\label{eq:gs-cutoff-bounds}
 g\le\frac{2r_j}{\sqrt q},\qquad
 2g-1\le\frac{8r_j}{\sqrt q}-1\le\frac{r_j}4-1<r_j.
\end{equation}

\medskip\noindent
\textbf{Products.}
Since  $k\le\sqrt q/32$ from \cref{thm:GScode}, we have
\[
 k\left(\frac{8r_j}{\sqrt q}-1\right)\le\frac{r_j}4-k\le\frac{r_j}4-1.
\]
Thus the product of any $f_1,\ldots,f_k\in\mathcal L((8r_j/\sqrt q-1)P_\infty)$ has no poles away from $P_\infty$ and pole order at most $r_j/4-1$ there, by \eqref{eq:gs-order-rules}. Since evaluation preserves multiplication,
\[
 \operatorname{ev}(f_1)\odot\cdots\odot\operatorname{ev}(f_k)
 =\operatorname{ev}\!\left(\prod_{i=1}^kf_i\right)\in\bigcode_j.
\]
Taking the linear span proves $\smallcode_j^{\odot k}\subseteq\bigcode_j$.

\medskip\noindent
\textbf{Distance and dimension.}
For $0\le a<r_j$ and nonzero $f\in\mathcal L(aP_\infty)$, \eqref{eq:gs-zero-bound} gives
\[
 \|\operatorname{ev}(f)\|_0
 \ge r_j-a>0.
\]
Evaluation is therefore injective on both spaces, and $\mathsf{dist}(\bigcode_j)\ge3r_j/4$. By \eqref{eq:gs-dimension-formula} and \eqref{eq:gs-cutoff-bounds},
\[
 \frac{6r_j}{\sqrt q}\le m_j=\frac{8r_j}{\sqrt q}-g\le\frac{8r_j}{\sqrt q},\qquad
 \widetilde m_j=\frac{r_j}4-g\le\frac{r_j}4.
\]
Thus $\smallcode_j,\bigcode_j$ are $(6/\sqrt q,3/4)$-compatible for $k$-products.

\medskip\noindent
\textbf{Computation.}
Fix an order of $\F_q$. Enumerate $a_0$ with $a_0^{\sqrt q}+a_0\ne0$, then extend each prefix by trying all $q$ choices for the next coordinate in \eqref{eq:gs-point-tuples}. Apply the cited basis algorithm to the two function spaces in \eqref{eq:gs-code-cutoffs}, using the polynomial bases above when $j=0$. The evaluations of each basis form the rows of a generator matrix. Encoding multiplies the basis coefficients by this matrix. For fixed $q$, these constructions and encoding take $\poly(r_j)$ time. See~\cite{Shum01} for more details.
\end{proof}

\subsection{Garcia--Stichtenoth codes in TCS works}\label{sec:gs-tcs}
Rubinstein~\cite{Rub18} uses GS-based codes in an MA protocol for Set Disjointness to prove SETH-based hardness of approximate nearest-neighbor search.
~\cite{KLM18} extend this approach to Merlin-assisted multiparty protocols using the $k$-product property, obtaining hardness of approximating Dominating Set.

For proof systems, ~\cite{BKKMS16} use GS-derived codes to obtain non-uniform PCPs with linear proof length and sublinear query complexity.
~\cite{BCG17} combine GS codes with interaction to obtain three-round IOPs with linear proof length and constant bit-query complexity.
~\cite{BHIRW24} use AG multiplication codes to construct linear-length dot-product proofs over fixed fields, verified by one linear query to the input and proof together.

Other applications include secret sharing and secure computation over small fields~\cite{CC06,Cheraghchi19,HVW24}.
Variants of GS codes support improved list decoding and multipoint local decoding~\cite{GP08,GX22,CXY20}.
They also yield pseudorandom generators and codes resilient to computationally bounded channels~\cite{Shpilka09,CT13,SS21}.
Their recursive structure enables subquadratic-time encoding after preprocessing~\cite{NW20}.

We bring this tool to NOF communication.
The randomized protocol uses $k$-product containment and constant relative distance to detect a false identity by checking one random coordinate.
GS codes combine a fixed field with linearly many independent coefficients, giving $O_k(1)$ communication; Reed--Solomon codes require a growing field and give $O_k(\log n)$ in the same construction.
A nondeterministic protocol must verify the global vector identity, although every player is missing one factor in each product.
After fixing the $\bigcode$-codewords, summing over an information set gives a generalized inner product on linearly many independent field symbols; \cref{thm:gip-bound} then bounds the measure of each accepting cylinder intersection and yields the $\Omega_k(n)$ lower bound.
%%% <<< end appendix.tex

\end{appendices}

\section*{Acknowledgement}
The authors would like to thank Shachar Lovett, Raghu Meka and Guangxu Yang for valuable feedback on an earlier version of this paper.
The authors also thank the Simons Institute for the Theory of Computing
for hosting the ICM 2026 Satellite Conference, where the authors
initiated this collaboration.

\paragraph{AI methodology.} We used GPT-5.6 Pro in developing the construction. The project grew out of an earlier work on a two-party separation between $\mathsf{BPP}$ and $\mathsf{P^{NP}}$, inspired by Gavinsky’s work~\cite{Gav26}. Motivated by that development, the authors proposed an algebraic approach to separating $\mathsf{BPP}$ from $\mathsf{NP}$ in the NOF model using the PCP machinery. During the discussions with AI, the AI suggested a construction using the $k$-product structure of Reed--Solomon codes which has been exploited in the PCP literature, unknown to the authors at the time. It later suggested using algebraic geometry codes to obtain the optimal separation. This process produced the construction described in \cref{sec:intro} and developed in \Cref{sec:coded-gip} and Appendix~\ref{app:supplementary}.

The authors prepared initial drafts and developed the technical exposition. Codex GPT-6 and Claude Opus-5.5 assisted with polishing, restructuring, and iterative discussion of the presentation, particularly the introduction for this version of the manuscript. The authors reviewed and finalized the mathematical arguments and exposition and take responsibility for the correctness, originality, and attribution of the entire manuscript.

\bibliographystyle{alpha}
% Add entries to references.bib and cite them before uncommenting this line.
\bibliography{stoc27-refs}

\end{document}